\documentclass[
  reprint,
  amsmath,amssymb,
  aps,prresearch,
  superscriptaddress,
  nofootinbib
]{revtex4-2}

\usepackage{graphicx}
\usepackage{siunitx}
\usepackage{xcolor}
\usepackage[colorlinks=true,allcolors=blue]{hyperref}

\begin{document}
\title{Role of Boundary Conditions in Optimal Transport with Memory}

\author{Luis Frieder Reinalter}
\affiliation{Fachbereich Physik, Universit\"at Konstanz, 78464 Konstanz, Germany}

\author{Stefania Scheurer}
\affiliation{Department of Stochastic Simulation and Safety Research for Hydrosystems, Institute of Hydraulic and Environmental Systems, University of Stuttgart, Stuttgart, Germany}
\affiliation{Cluster of Excellence SimTech, University of Stuttgart, Stuttgart, Germany}

\author{Clemens Bechinger}
\affiliation{Fachbereich Physik, Universit\"at Konstanz, 78464 Konstanz, Germany}
\affiliation{Centre for the Advanced Study of Collective Behaviour,
             Universit\"at Konstanz, 78464 Konstanz, Germany}

\date{\today}

\begin{abstract}
Optimal finite-time driving strategies are known to depend strongly on the constraints imposed on the system. Here, we investigate experimentally and theoretically how relaxing positional constraints affects the work required to transport a colloidal particle through a viscoelastic fluid. We compare two protocols of equal duration. With fixed endpoints, the mean particle trajectory starts at A and ends at B. With free endpoints, it is only required to pass through A and subsequently B. While both formulations yield identical optimal protocols in a purely viscous liquid, they lead to qualitatively different trajectories in a viscoelastic fluid. Above a threshold duration, the optimal strategy with free endpoints involves reversals of the particle motion, allowing energy stored in slowly relaxing degrees of freedom to be recovered. Despite the longer path, the required mean work is substantially reduced compared with protocols with fixed endpoints. The relative work reduction is most pronounced for protocol durations comparable to the relaxation time of the fluid. More generally, our results suggest that in systems with memory, motion before and after a prescribed transfer can be exploited to reduce the total work without extending the protocol duration.
\end{abstract}

\maketitle

\paragraph*{Introduction.}
Optimal finite-time control seeks to minimize the work required to drive microscopic systems under prescribed constraints~\cite{seifert_stochastic_2012,schmiedl_optimal_2007,aurell_optimal_2011,sivak_thermodynamic_2012,blaber_optimal_2023,loos_universal_2024,monter_optimal_2025}. A paradigmatic example is the transport of a colloidal particle between two locations A and B within a prescribed time $t_f$. Even for this simple task, different constraints can be imposed, e.g.\ whether the initial and final positions of the optical trap or those of the particle are prescribed~\cite{schmiedl_optimal_2007,aurell_optimal_2011,sivak_thermodynamic_2012,blaber_optimal_2022,blaber_optimal_2023,loos_universal_2024,oikawa_experimentally_2025}, or whether the system starts in equilibrium or in a nonequilibrium steady state~\cite{monter_optimal_2025}. While the former distinction arises from the finite relaxation time of the particle, the latter affects the amount of energy that can be recovered from the initial state. Depending on these conditions, the driving strategies that minimize work can differ qualitatively.

The choice of constraints becomes particularly relevant in systems with memory, where the dynamics of the observed degrees of freedom are coupled to hidden degrees of freedom~\cite{mehl_role_2012,muruga_extraction_2026}. In viscoelastic fluids, for example, part of the mechanical energy supplied during particle motion is temporarily stored in slowly relaxing degrees of freedom of the surrounding medium. The subsequent recovery of this energy has been demonstrated experimentally~\cite{ginot_energy_2025}, investigated theoretically in more general non-Markovian systems~\cite{wisniewski_ultrafast_2026}, exploited to improve the performance of colloidal heat engines~\cite{gomez-solano_work_2021,roy_harnessing_2023}, and shown to play an important role in optimal finite-time transitions between nonequilibrium steady states~\cite{monter_optimal_2025,luo_optimal_2026}. 
In such systems, prescribing the position of the particle does not fix the state of the hidden degrees of freedom. While optimal transport in viscoelastic fluids has been studied for constraints imposed on the trap and for a prescribed initial state of the fluid~\cite{loos_universal_2024,monter_optimal_2025,luo_optimal_2026,goswami_optimal_2026}, it remains unclear how energy storage and recovery affect the minimum work when the constraints on the initial and final positions of the particle are relaxed.
In particular, how does the minimum work change if the particle is only required to pass through A and subsequently B within $t_f$, rather than starting at A and ending at B?

Here, we address this question experimentally and theoretically for a colloidal particle driven through a viscoelastic solution. We compare two formulations of the transport problem, both starting from equilibrium. In the first, which we refer to as fixed endpoints, the mean particle position is prescribed at A initially and at B at the end of the protocol. In the second, referred to as free endpoints, the mean particle position must pass through A and subsequently B within the prescribed time $t_f$, while its initial and final positions are optimized with respect to work. In a purely viscous liquid, this additional freedom offers no advantage, and both formulations yield the same optimal protocol. In the viscoelastic fluid, our model predicts a threshold duration above which the optimal mean trajectory with free endpoints reverses direction at A and B. These reversals allow the particle to recover part of the mechanical energy stored in the fluid. In our experiments, this reduces the work by more than half when $t_f$ is comparable to the relaxation time of the fluid, although the particle travels a longer path.

\begin{figure}
\includegraphics[width=\columnwidth]{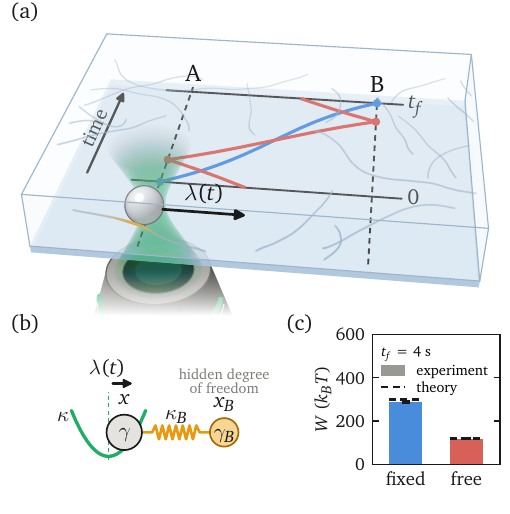}
\caption{\textbf{Transport task with fixed and free endpoints.} (a) A silica particle held by an optical trap in a wormlike micellar solution is transported from A to B by moving the trap position $\lambda(t)$, starting from equilibrium. Schematics in the sample show optimal mean trajectories as position versus time for $t_f = 4$\,s. Fixed endpoints (blue): the mean tracer position is at A at $t=0$ and at B at $t=t_f$. Free endpoints (red): the mean tracer position has to pass A and subsequently B within $t_f$, while its initial and final positions are optimized. The system is equilibrated at the optimal initial position between A and B before the protocol. (b) Bath-particle model: the tracer at $x(t)$ is confined by the harmonic potential of the laser trap (stiffness $\kappa$, center $\lambda$) and experiences the friction $\gamma$. It is coupled by a spring $\kappa_B$ to a bath particle $x_B(t)$ with friction $\gamma_B$, which represents the hidden degree of freedom of the fluid. (c) Mean total work for fixed and free endpoints at $t_f = 4$\,s and $D = 1$\,$\mu$m. Bars show experimental values of $(288 \pm 4)\,k_\mathrm{B}T$ and $(118 \pm 3)\,k_\mathrm{B}T$, respectively (mean $\pm$ standard error, 21 realizations each). Dashed lines indicate the corresponding theoretical predictions of $299\,k_\mathrm{B}T$ and $120\,k_\mathrm{B}T$.}
\label{fig1}
\end{figure}

\paragraph*{Experiment and model.}
Our experiments are performed with silica particles of diameter 2.71\,$\mu$m, which are suspended in an 8\,mM equimolar solution of cetylpyridinium chloride (CPyCl) and sodium salicylate (NaSal) in water at 25\,$^\circ$C. At this concentration, the surfactants form an entangled network of wormlike micelles, which results in a viscoelastic fluid with relaxation times of several seconds~\cite{cates_statics_1990}. A single particle, the tracer particle (referred to as the tracer in the following), is held by an optical trap with stiffness $\kappa = (9.0 \pm 0.9)$\,pN\,$\mu$m$^{-1}$, which is created by a laser beam (wavelength 532\,nm) focused by a 100$\times$, NA = 1.45 objective. The trap position $\lambda(t)$ is set by a piezo-controlled mirror and recorded at 1\,kHz, and the tracer position $x(t)$ is determined by video microscopy at 1\,kHz with a precision of 6\,nm [Fig.~\ref{fig1}(a)]. From the measured trajectories we obtain the accumulated work, $W(t) = -\kappa\int_0^{t} [x(t')-\lambda(t')]\,d\lambda(t')$, using the recorded trap position and the midpoint (Stratonovich) rule~\cite{sekimoto_stochastic_2010}.
This captures the work of the jumps, which the mirror completes within a few samples (see SM~\cite{reinalter_supplemental_2026}). Before each protocol, the trap is moved to the protocol's initial position and held there for 100 s. This is much longer than the relaxation time of the fluid, so the tracer and fluid are in equilibrium at $t=0$. For fixed endpoints, this position is A. For free endpoints, it is the optimal initial position between A and B, at a distance $d$ from A, which is calculated in advance for each $t_f$ (see SM~\cite{reinalter_supplemental_2026}).

To describe the tracer dynamics, we use the bath-particle model, which qualitatively reproduces the motion of colloidal particles in wormlike micellar solutions~\cite{ginot_recoil_2022,caspers_how_2023,goychuk_viscoelastic_2009,kharchenko_flashing_2012,raikher_brownian_2013}. The tracer particle with friction coefficient $\gamma$ is coupled by a harmonic spring of stiffness $\kappa_B$ to a bath particle at position $x_B(t)$ with friction coefficient $\gamma_B$. Spring and bath particle, together referred to as the bath, represent the slowly relaxing, hidden degree of freedom of the fluid [Fig.~\ref{fig1}(b)]:
\begin{align}
\gamma \dot x(t) &= -\kappa (x-\lambda(t)) - \kappa_B (x(t)-x_B(t)) + \xi, \nonumber\\
\gamma_B \dot x_B(t) &= -\kappa_B (x_B(t)-x(t)) + \xi_B .
\label{eq:model}
\end{align}

Here, $\xi$ and $\xi_B$ are delta-correlated thermal noises, and the bath particle relaxes with a time constant $\tau_B = \gamma_B/\kappa_B$. We describe the fluid by a single bath particle with $\kappa_B = (2.56 \pm 0.24)$\,pN\,$\mu$m$^{-1}$ and $\tau_B = (10.0 \pm 1.0)$\,s. Faster relaxation modes of the fluid are incorporated into the effective friction coefficient of the tracer, $\gamma = (0.45 \pm 0.28)$\,pN\,s\,$\mu$m$^{-1}$. All parameters were determined independently on the same sample prior to the measurements. We obtained $\kappa$ from the fluctuations of the tracer in the static trap and $\gamma$, $\kappa_B$, and $\gamma_B$ from an energy-recuperation experiment~\cite{ginot_energy_2025} (see SM~\cite{reinalter_supplemental_2026}). The uncertainties are standard deviations from a bootstrap over the cycles of this experiment, including a 10\,\% uncertainty of $\kappa$ (see SM~\cite{reinalter_supplemental_2026}).

In the following, $x(t)$ and $x_B(t)$ denote the ensemble-averaged positions of the tracer and the bath particle, respectively, and $W(t)$ denotes the mean accumulated work. All stored energies are given relative to their equilibrium values. For a prescribed trap trajectory and constant trap stiffness, the mean work depends on the tracer motion only through its mean trajectory. When the protocol ends with a jump of the trap onto the mean tracer position, Eq.~(\ref{eq:model}) allows us to express the mean total work $W=W(t_f)$ as a functional of the mean tracer velocity $v(t)=\dot{x}(t)$ alone,
\begin{align}
W[v] = &\gamma \int_0^{t_f} v(t)^2\, dt \nonumber
\\
&+ \frac{\kappa_B}{2} \int_0^{t_f}\!\!\int_0^{t_f} e^{-|t-t'|/\tau_B}\, v(t)\, v(t')\, dt\, dt' .
\label{eq:work}
\end{align}
The first term is the tracer dissipation, i.e., the energy dissipated by the friction $\gamma$ of the tracer, which is local in time. The second term couples the velocities at different times and accounts for the energy transferred to the bath, where it is partly dissipated and partly elastically stored.

\paragraph*{Task.}
Since the system starts in equilibrium, $x(0)=x_B(0)$ and no excess elastic energy is stored in the bath. For fixed endpoints, $x(0)=A$, whereas for free endpoints, $x(0)=A+d$, where the distance $d$ is chosen to minimize the mean work.
Within the interval $[0, t_f]$, the mean tracer position has to reach A at a time $t_A$ and subsequently B at a time $t_B$, with $D = B - A = 1$\,$\mu$m. For fixed endpoints, $t_A = 0$ and $t_B = t_f$, whereas for free endpoints $t_A$ and $t_B$, and thereby the initial and final positions of the tracer, are part of the optimization, as illustrated in Fig.~\ref{fig1}(a). Note that these constraints apply to the tracer, not to the trap: if only the trap had to pass A and B, it could jump there and back instantaneously at no cost. For the same reason, work-minimizing protocols are usually derived with the potential fixed at the initial and final times~\cite{schmiedl_optimal_2007,tojo_optimizing_2026,muratore-ginanneschi_what_2026}. Since all protocols admissible for fixed endpoints are also admissible for free endpoints, relaxing the endpoint constraints cannot increase the minimum mean work. In both cases, $W$ is evaluated over the full interval $[0,t_f]$, i.e., for free endpoints
including the motion before A and after B, whereas the preparation of the initial equilibrium state is excluded. Both protocols are optimized for identical fluid parameters, distance $D$, and duration $t_f$ (see SM~\cite{reinalter_supplemental_2026}), so that any reduction in work arises solely from the relaxed constraints.

\begin{figure*}
\includegraphics[width=0.7\textwidth]{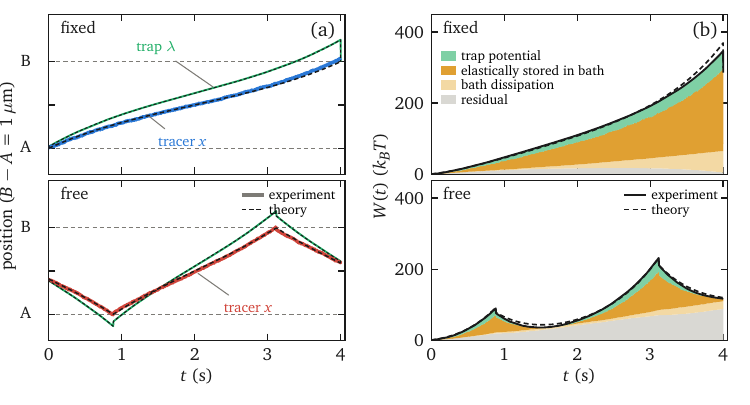}
\caption{\textbf{Fixed and free endpoints.} (a) Measured mean trajectories of the tracer $x(t)$ (thick blue and red lines) and the trap $\lambda(t)$ (thin green lines) for fixed (top) and free (bottom) endpoints, averaged over 21 realizations each. Black dashed
lines show the theoretical predictions for $t_f = 4$\,s and $D = 1\,\mu$m. For free endpoints, the mean tracer trajectory starts at $A+d$, reaches A and B at $t_A = 0.88$\,s and $t_B = 3.12$\,s, respectively, and ends at $B-d$, with $d = 0.41\,\mu$m. (b) Accumulated mean work $W(t)$ supplied by moving the trap for fixed (top) and free (bottom) endpoints. Solid and dashed black lines show experimental data and theoretical predictions, respectively. The shaded areas indicate the excess trap potential energy (green), elastic bath energy (orange), and bath dissipation (light orange). The residual (gray) is obtained by subtracting these three contributions from the measured mean work $W(t)$. Because it is a remainder, it also absorbs any mismatch between measurement and model, which causes the slight, unphysical decrease of the gray area for fixed endpoints at late times.}
\label{fig2} 
\end{figure*}

Without coupling to the hidden degree of freedom
($\kappa_B = 0$), Eq.~(\ref{eq:work}) reduces to
$W[v] = \gamma\int_0^{t_f} v(t)^2\,dt$.
The minimum work for the transfer from A to B is
$W=\gamma D^2/(t_B-t_A)$, corresponding to motion
at constant velocity. Any additional motion outside
the interval $[t_A,t_B]$ increases the work.
Fixed and free endpoints therefore lead to the same optimal protocol, with $W = \gamma D^2/t_f$. For a related discussion of the role of final-state constraints in optimal transport, see Ref.~\cite{tojo_optimizing_2026}. Any difference between the two optimal protocols in the present model thus originates from the coupling
to the hidden degree of freedom.

\paragraph*{Fixed and free endpoints.}

Figure~\ref{fig2}(a) shows the measured mean trajectories
(21 realizations) of the trap and tracer for $t_f = 4$\,s.
For fixed endpoints, the tracer moves monotonically from
A to B. For free endpoints, the tracer starts between A
and B at a distance $d$ from A. It initially moves towards
A, reverses its direction upon reaching A, and moves
towards B, where it reverses its direction again.
The trajectory is point-symmetric in time, in agreement with the time-reversal symmetry of optimal protocols~\cite{loos_universal_2024}, so that the tracer ends a distance $d$ before B.

Although the tracer covers almost twice the distance within the same time, and moves faster near the two turning points, the measured total work is 59\,\% smaller than for fixed endpoints [Fig.~\ref{fig1}(c)]. In a viscous liquid, where the dissipation increases with the square of the velocity, such a trajectory would require more work.

\paragraph*{Energy storage and recovery.}
Energy stored in a viscoelastic fluid is released once the driving stops, where it leads to a recoil of the tracer~\cite{gomez-solano_transient_2015,ginot_recoil_2022}, and can be partly recovered when the driving is reversed~\cite{ginot_energy_2025}. Such energy recuperation is the origin of the reduction, as the energy balance of the system shows [Fig.~\ref{fig2}(b)]. In the bath-particle model, the bath particle is coupled to the tracer by a harmonic spring of stiffness $\kappa_B$ and relaxes towards the tracer position with a characteristic time $\tau_B$. Since $x_B(t)$ is not directly accessible, we obtain it by inserting the measured mean tracer trajectory into Eq.~(\ref{eq:model}):
\begin{equation}
x_B(t) = x(t) - \int_0^t e^{-(t-t')/\tau_B}\, v(t')\, dt' ,
\label{eq:xB}
\end{equation}
where $v = \dot x$ and $x_B(0) = x(0)$. The accumulated work up to the time $t$ then consists of four parts:
\begin{align}
W(t) = {}& \underbrace{\gamma \int_0^t v(t')^2\, dt'}_{\text{tracer dissipation}} + \underbrace{\gamma_B \int_0^t v_B(t')^2\, dt'}_{\text{bath dissipation}} \nonumber
\\
&+ \underbrace{\frac{\kappa_B}{2}\,\big[x(t) - x_B(t)\big]^2}_{\text{elastic bath energy}} + \underbrace{\frac{\kappa}{2}\,\big[\lambda(t) - x(t)\big]^2}_{\text{tracer potential energy}} ,
\label{eq:balance}
\end{align}
with $v_B = \dot x_B$. The first two terms are the energies dissipated by the friction of the tracer and of the bath particle, respectively. The third term is the energy elastically stored in the bath, i.e., in the spring between tracer and bath particle, which can still be returned to the tracer. The last term is the potential energy of the tracer in the trap, which is returned with the final jump yielding the total work. In Fig.~\ref{fig2}(b), $W(t)$ and the \textit{trap potential} are measured. The \textit{elastically stored} energy and the \textit{bath dissipation} follow from Eq.~(\ref{eq:xB}) with the measured $x(t)$. The \textit{tracer dissipation} is the remainder and thus contains any deviation from the model.

For fixed endpoints, most of the work is still elastically stored in the bath when the trap and the tracer arrive at B, as also found in Ref.~\cite{loos_universal_2024} for protocols with prescribed initial and final trap positions. The fixed endpoint condition $x(t_f)=B$ leaves the mean position of the bath particle $x_B(t_f
)$ unconstrained. If the trap is subsequently held at B, the excess elastic energy is dissipated as the system relaxes towards equilibrium.

For free endpoints, part of the work supplied during the initial motion away from B is stored as elastic energy in the bath. After the reversal at A, the release of this energy allows the tracer to temporarily remain ahead of the moving trap. The tracer thus exerts a force on the trap in its direction of motion, so that $W(t)$ decreases. The same mechanism applies after the reversal at B, where the bath pulls the tracer back towards A. As a result, little excess elastic energy remains in the bath at the end of the protocol. The measured work agrees well with the model prediction [Figs.~\ref{fig1}(c) and \ref{fig2}(b)].


\begin{figure}
\includegraphics[width=\columnwidth]{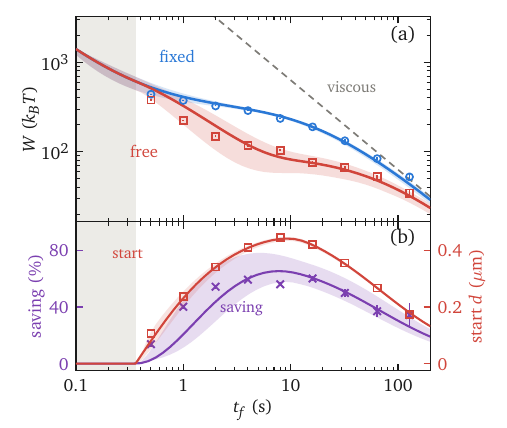}
\caption{\textbf{Dependence on the duration $t_f$.} (a) Minimal theoretical work $W$ versus $t_f$ for fixed (blue) and free (red) endpoints (lines) and measured work $W$ (circles: fixed, squares: free; error bars: standard error of 21 trajectories). Dashed line: viscous liquid with the same zero-shear friction $\gamma + \gamma_B$, where $W = (\gamma + \gamma_B)D^2/t_f$ for both. (b) Left axis (purple): relative work reduction $1 - W_\mathrm{free}/W_\mathrm{fixed}$ (``saving''), theory (line) and experiment (crosses; error bars from the standard errors of both works). Right axis (red): distance $d$ (``start $d$'') between the initial tracer position and A for free endpoints. Line: optimal $d$ of the model, which also sets the initial trap position in the experiment. Squares: distance between the measured rest position and the first turning point of the measured mean trajectory. The initial start points ($d = 0$) of the fixed protocols are left out for better readability. Shaded bands: 68\,\% range of the model predictions for the executed protocols over the 100 bootstrap parameter sets of the energy-recuperation fit (see SM~\cite{reinalter_supplemental_2026}). The calibration uncertainty of $\kappa$, which rescales measured and predicted works alike, is not included. Gray region: $t_f < T_c$ in the model.}
\label{fig3}
\end{figure}
\paragraph*{Dependence on the duration $t_f$.}
Figure~\ref{fig3}(a) shows the total work $W$ as a function of $t_f$. Free endpoints require less work at all durations studied. Figure~\ref{fig3}(b) shows the relative reduction of the work together with the distance $d$ between the initial position of the tracer and A, which measures the size of the detour. Both follow the same trend: according to the model, they vanish below a threshold duration $T_c$ (a range not covered by our measurements), are largest for $t_f$ of the order of $\tau_B$, and decrease again for longer durations. This behavior is governed by two time scales. A detour reduces the elastic energy remaining in the
bath at the end of the protocol but increases tracer
dissipation. A reduction in work therefore requires
$t_f > T_c$, while energy storage and recovery become
less effective for $t_f \gg \tau_B$.
The threshold duration $T_c$ can be estimated in the
elastic limit $t_f \ll \tau_B$, where the displacement
of the bath particle is negligible. The bath thus acts
as a purely elastic spring of stiffness $\kappa_B$,
anchored at the initial tracer position. Its contribution
to the total work is $\kappa_B s^2/2$, where $s$ is the
net displacement of the tracer. For fixed endpoints, $s = D$. For free endpoints, the tracer starts at $A + d$ and ends at $B - d$, so that $s = D - 2d$, but it has to cover the longer path $D + 2d$ in the same time. The tracer dissipation for a path of length $L$ is at least $\gamma L^2/t_f$, which is reached at constant speed. In this limit, the minimal total work for a given $d$ is therefore
\begin{equation}
W = \frac{\gamma (D + 2d)^2}{t_f} + \frac{\kappa_B}{2}\,(D - 2d)^2 .
\label{eq:Wd}
\end{equation}
Unconstrained minimization with respect to d yields
\begin{equation}
d = \frac{D}{2}\,\frac{t_f - 2\gamma/\kappa_B}{t_f + 2\gamma/\kappa_B} .
\label{eq:d}
\end{equation}
The optimal distance $d$ is positive only for $t_f > 2\gamma/\kappa_B$. For shorter durations, the additional tracer dissipation associated with a detour exceeds the reduction in elastic energy remaining in the bath at the end of the protocol. The minimum therefore occurs at $d=0$, and the optimal protocols for fixed and free endpoints coincide (shaded region in Fig.~\ref{fig3}). We therefore define the critical duration
\begin{equation}
T_c := \frac{2\gamma}{\kappa_B} ,
\label{eq:Tc}
\end{equation}
above which $d$ grows continuously from zero towards $D/2$.
Inserting Eq.~(\ref{eq:d}) into Eq.~(\ref{eq:Wd}) relates the work reduction directly to the size of the detour,
\begin{equation}
1-\frac{W_\mathrm{free}}{W_\mathrm{fixed}} = \left(\frac{2d}{D}\right)^2 ,
\label{eq:reduction}
\end{equation}
valid for $t_f \ll \tau_B$. Just above $T_c$, $d$ thus grows linearly with $t_f - T_c$, whereas the reduction grows quadratically.
The larger $d$, the less elastic energy is left in the bath at the end of the protocol, which is why the reduction of the work follows the same trend as $d$ [Fig.~\ref{fig3}(b)]. For the best-fit parameters of our fluid, Eq.~(\ref{eq:Tc}) yields $T_c \approx 0.35$\,s (68\,\% range of the bootstrap parameter sets 0.11--0.53\,s, see SM~\cite{reinalter_supplemental_2026}). This estimate lies below the shortest protocol duration investigated experimentally, $t_f = 0.5$\,s, for which a reduction in work is already observed [Fig.~\ref{fig3}(b)]. For finite $\tau_B$, the optimal speed is no longer constant [Fig.~\ref{fig2}(a)], and Eq.~(\ref{eq:Tc}) provides only an approximation. For our experimental parameters, however, it differs by less than 3\,\% from the prediction of the full model (see SM~\cite{reinalter_supplemental_2026}).

According to Eq.~(\ref{eq:Wd}) the reduction would keep increasing with $t_f$. However, it is limited by the relaxation of the bath: once $t_f$ becomes comparable to $\tau_B$, part of the stored energy is dissipated by the bath particle before it can be recovered. The reduction is therefore largest for $t_f$ of the order of $\tau_B$, about 60\,\%. Here, $d$ reaches about $0.44$\,$\mu$m, close to $D/2$, so that the tracer ends almost where it started and hardly any elastic energy is left in the bath.

For long durations, $t_f \gg \tau_B$, the bath particle follows the tracer closely. The spring is hardly stretched, so little energy can be stored and recovered, and the fluid behaves like a viscous liquid with the zero-shear friction $\gamma + \gamma_B$. As in a viscous liquid, a detour then only adds dissipation, so $d$ decreases again. Both total works (fixed and free) approach $(\gamma + \gamma_B)D^2/t_f$ [dashed line in Fig.~\ref{fig3}(a)], and the work reduction goes to zero.

At short durations, the measured reduction exceeds the model prediction: at $t_f = 1$\,s it is about 40\,\% compared with the predicted 21\,\% and lies at the upper edge of the uncertainty band, and at $t_f = 0.5$\,s it is about 14\,\% compared with 3\,\% and lies above the band [Fig.~\ref{fig3}(b)]. The uncertainty in the model prediction is dominated by the effective tracer friction coefficient $\gamma$, which is only weakly constrained by the energy-recuperation experiment (see SM~\cite{reinalter_supplemental_2026}). In our model, faster relaxation modes of the fluid are incorporated into $\gamma$. For protocol durations comparable to their relaxation times, these modes may also store elastic energy that can be recovered with free endpoints. This could account for part of the discrepancy between theory and experiment at short protocol durations.
\paragraph*{Discussion.}
In summary, we have shown experimentally and theoretically that relaxing the endpoint constraints can substantially reduce the minimum mean work required to transport a colloidal tracer through a viscoelastic fluid within a prescribed time. With free endpoints, the mean tracer trajectory is longer and reverses direction twice, yet the measured mean work is up to 60\,\% lower than for fixed endpoints. While longer paths can also reduce the transport cost of hydrodynamically coupled particles~\cite{monter_energy-efficient_2026}, the energetic advantage of a longer path for a single tracer in the present system originates from the memory of the fluid. For fixed endpoints, a substantial fraction of the supplied work remains elastically stored in the bath at the end of the protocol. With free endpoints, the reversals of the tracer motion allow more of this energy to be recovered within the same protocol duration.

Our results suggest that extending the optimization of final states~\cite{tojo_optimizing_2026} to systems with memory requires accounting for the energy stored in hidden degrees of freedom, which is not uniquely determined by the state of the observed degrees of freedom. How the energetic benefits of relaxing endpoint constraints are affected by feedback~\cite{reinalter_work_2026-1} or by the nonlinear response of the fluid at higher driving velocities~\cite{ditz_nonlinear_2024} remains to be investigated. A particularly relevant question for more complex viscoelastic environments, such as polymer solutions or the cytoplasm~\cite{wirtz_particle-tracking_2009}, is how a broad spectrum of relaxation times affects the onset of trajectory reversals and the protocol duration at which the relative work reduction is largest.

\begin{acknowledgments}
We thank Biswajit Das and Felix Ginot for helpful discussions. C.B. acknowledges support from the Deutsche Forschungsgemeinschaft (DFG, German Research Foundation) through SFB~1432 (Project No.~425217212) and from the European Research Council (ERC) under the Advanced Grant BRONEB (Grant Agreement No.~101141477). S.S. acknowledges funding from the DFG under Germany's Excellence Strategy -- EXC~2075 -- 390740016. We also acknowledge support from the Stuttgart Center for Simulation Science (SimTech).
\end{acknowledgments}

\section*{Data availability}
The data that support the findings of this article, together with the code used to compute the optimal protocols and to analyze the measurements, are openly available~\cite{reinalter_role_2026}.

\bibliography{references}

\end{document}